\documentclass[11pt,twoside]{article}

\usepackage{graphicx}
\usepackage{a4wide}
\usepackage{amsfonts}
\usepackage{amssymb}
\usepackage{amsmath}
\usepackage{graphicx}

\newcommand{\ignore}[1]{}

\def\@begintheorem#1#2{\par\bgroup{\sc #1\ #2. }\it\ignorespaces}
\def\@opargbegintheorem#1#2#3{\par\bgroup{\sc #1\ #2\ (#3). } \it\ignorespaces}
\def\@endtheorem{\egroup}
\newtheorem{theorem}{Theorem}[section]
\newtheorem{corollary}[theorem]{Corollary}
\newtheorem{lemma}[theorem]{Lemma}

\newtheorem{example}[theorem]{Example}
\newtheorem{proposition}[theorem]{Proposition}
\newtheorem{definition}[theorem]{Definition}
\newcommand{\bt}[1]{\begin{theorem}\label{#1}}
\newcommand{\bc}[1]{\begin{corollary}\label{#1}}
\newcommand{\bl}[1]{\begin{lemma}\label{#1}}
\newcommand{\be}[1]{\begin{example}\label{#1}}
\newcommand{\bp}[1]{\begin{proposition}\label{#1}}
\newcommand{\ba}[1]{\begin{algorithm}\rm\label{#1}}
\newcommand{\bd}[1]{\begin{definition}\rm\label{#1}}{\normalsize }

\newcommand{\et}{\end{theorem}}
\newcommand{\ec}{\end{corollary}}
\newcommand{\el}{\end{lemma}}
\newcommand{\ee}{\end{example}}
\newcommand{\ep}{\end{proposition}}
\newcommand{\ed}{\end{definition}}
\newcommand{\epr}{{\ \vbox{\hrule\hbox{%
\vrule height1.3ex\hskip0.8ex\vrule}\hrule}}\\\par}

\def\Z{\mathbb{Z}}
\def\F{{\cal F}}

\begin{document}

\title{\bf Line Sum Optimization is Hard}

\author{
Shmuel Onn
\thanks{\small Technion - Israel Institute of Technology.
Email: onn@technion.ac.il}
}
\date{}

\maketitle

\begin{abstract}
The {\em line sum optimization problem} asks for a $(0,1)$-matrix minimizing the sum of given functions
evaluated at its row and column sums. It was known to be solvable in polynomial time
when restricted to monotone matrices, that is, with nonincreasing row and column sums,
and conjectured to be solvable in polynomial time even without this restriction.
Here we refute this conjecture and show that the problem is in fact NP-hard.

The line sum problem is a special case of the {\em degree sequence optimization problem} which asks for
a subgraph of a given graph $G$ minimizing the sum over all vertices of a given function at that
vertex evaluated at the subgraph degree of that vertex. The line sum problem corresponds to $G=K_{m,n}$
the complete bipartite graph, so the problem over $G=K_{m,n}$ is NP-hard as well. Over the complete graph
$G=K_r$ the problem was known to be solvable in polynomial time when all vertex functions are the same,
and conjectured to be solvable in polynomial time even without this restriction. Here we
refute this conjecture too and show that the problem over $G=K_r$ is in fact NP-hard too.

\end{abstract}

\section{Introduction}
\label{intro}

For a positive integer $n$ let $[n]:=\{1,2,\dots,n\}$. For an $m\times n$ matrix $A$ let
$r_i(A):=\sum_{j=1}^n A_{i,j}$ for $i\in[m]$ be its row sums
and let $c_j(A):=\sum_{i=1}^m A_{i,j}$ for $j\in[n]$ be its column sums.

\vskip.2cm
We consider the following algorithmic problem.

\vskip.2cm\noindent{\bf Line Sum Optimization (LSO).} Given $m,n$ and functions
$f_i:\{0,1,\dots,n\}\rightarrow\Z$ for $i\in[m]$ and $g_j:\{0,1,\dots,m\}\rightarrow\Z$
for $j\in[n]$, find an $m\times n$ $(0,1)$-matrix, $A\in\{0,1\}^{m\times n}$, minimizing
$$\F(A)\ :=\ \sum_{i=1}^m f_i(r_i(A))+\sum_{j=1}^n g_j(c_j(A))\ .$$

\vskip.2cm
For instance, for $m=n=4$, and functions $f_i(x)=(x-1)^2(x-3)^2$ for $i\in[4]$ and
$g_j(x)=(x-2)^2(x-3)^2$ for $j\in[4]$, an optimal solution is the following matrix,
with row sums $(r_1,r_2,r_3,r_4)=(3,3,3,1)$ and column sums
$(c_1,c_2,c_3,c_4)=(3,3,2,2)$, and value $\F(A)=0$,
$$A\ = \left(\begin{array}{cccc}
1&1&1&0\\
1&1&1&0\\
1&1&0&1\\
0&0&0&1\\
\end{array}
\right)\ .$$

In \cite{KO}, extending results of \cite{Onn1}, it was shown that if the optimization
is over {\em monotone} matrices only, i.e. with nonincreasing row and column sums,
$r_1\geq\cdots\geq r_m$ and $c_1\geq\cdots\geq c_n$, as the matrix in the example above,
then the problem is solvable in polynomial time. This implies in particular that if all
row functions are the same, $f_1=\cdots=f_m$, and all column functions are the same,
$g_1=\cdots=g_n$, then the problem is solvable in polynomial time. The proof was based on
a very intricate reduction of the line sum optimization problem to a shortest path problem
on a complex auxiliary directed graph whose vertices where indexed by suitable septuples
of integers, which suitably encoded the classical criterion of \cite{Rys} for the existence of
monotone $(0,1)$-matrices with given row and column sums, see \cite{KO} for details.

It was conjectured in \cite{KO} that the problem is efficiently solvable even without the restriction
to monotone matrices. Here we show that this is not the case, and the general problem is NP-hard.
So the efficient solution over monotone matrices in \cite{KO} is in a sense best possible.

\bt{line-sumcomplete_bipartite}
The line sum optimization problem is NP-hard, hence presumably intractable.
\et

\vskip.2cm
The line sum problem is a special case of the {\em degree sequence optimization problem}.
Let $G=(V,E)$ be a given simple graph. For edge subset $F\subseteq E$ and vertex $v\in V$
let $d_v(F)$ denote the degree of $v$ in the spanning subgraph $(V,F)\subseteq G$.
For each $v\in V$ let $f_v:\Z\rightarrow\Z$ be a given function. These functions
induce a function $\F$ on subsets $F\subseteq E$ by the expression
$$\F(F)\ :=\ \sum_{v\in V} f_v(d_v(F))\ .$$

The line sum problem is a special case of the following degree sequence problem.

\vskip.2cm\noindent{\bf Degree Sequence Optimization (DSO).}
Given $G=(V,E)$ and $f_v$ for each $v\in V$, solve
$$\min\ \left\{\F(F)\ :\ F\subseteq E\right\}\ .$$

\vskip.2cm
Indeed, identifying matrices $A\in\{0,1\}^{m\times n}$ with bipartite graphs $(V,F)$, where\break
$V:=\{u_1,\dots,u_m\}\uplus\{w_1,\dots,w_n\}$ and $F:=\{\{u_i,w_j\}\,:\,A_{i,j}=1\}$, the line sum
problem reduces to the degree sequence problem with $G=K_{m,n}$ the complete bipartite graph on $V$.

The DSO problem is solvable in polynomial time over arbitrary graphs $G$ when all functions are
convex \cite{AS,BH} using the theory of matching, and when all functions are concave \cite{Onn2}
using the theory of submodular functions.
Theorem \ref{complete_bipartite} shows that when not all functions are convex or concave,
the problem is NP-hard even over the complete bipartite graph $G=K_{m,n}$.

\bt{complete_bipartite}
The DSO problem over the complete bipartite graph $G=K_{m,n}$ is NP-hard.
\et

The degree sequence optimization problem over the complete graph $K_r$ was considered in \cite{DLMO},
where it was shown to be solvable in polynomial time when all functions are the same, $f_v=f$
for all $v\in V$, using the classical characterization in \cite{EG} of degree sequences of graphs.

It was conjectured in \cite{DLMO} that the problem over $K_r$ is efficiently solvable even with arbitrary
functions. Here we show that this is not the case, and the general problem is NP-hard.

\bt{complete}
Degree sequence optimization over the complete graph $G=K_r$ is NP-hard.
\et

\section{Proof of the line sum and complete bipartite graph theorems}
\label{proof_line}

The {\em partition by $3$-sets problem} is the following: given $3$-subsets
$S_1,\dots,S_n\subseteq[m]$, decide if there exists $J\subseteq[n]$ with
$[m]=\uplus_{j\in J}S_j$, that is, if some subfamily of the $S_j$ partitions $[m]$.

The problem is NP-complete \cite{GJ}. Given an input for this problem, we construct
an input for the line sum problem, having optimal objective value $0$
if and only if there is a partition, showing the latter is NP-hard.
Given the $S_j$, construct functions as follows. Define $S_0:=\emptyset$.

For $i=1,\dots,m$ and $k=0,1,\dots,n$, let
$$
f_i(k)\ =\ -{k+1\choose2}+
\left\{
  \begin{array}{ll}
    0, & \hbox{if $i\in S_k$;} \\
    1, & \hbox{otherwise.}
  \end{array}
\right.
$$

For $j=1,\dots,n$ and $k=0,1,\dots,m$, let
$$
g_j(k)\ =\ jk+
\left\{
  \begin{array}{ll}
    0, & \hbox{if $k$ is a multiple of $3$;} \\
    1, & \hbox{otherwise.}
  \end{array}
\right.
$$

Fix a matrix $A$ and let $r_i=r_i(A)$ and $c_j=c_j(A)$. Since
$\sum_{j=1}^n jc_j=\sum_{i=1}^m\sum_{j=1}^n jA_{ij}$,
\begin{eqnarray*}
\F(A)
& = & \sum_{i=1}^m\left(-{r_i+1\choose2}\right)
+\bigl|\{i:i\notin S_{r_i}\}\bigr|
+\sum_{j=1}^n jc_j
+\bigl|\{j:c_j\ \mbox{is not a multiple of $3$}\}\bigr| \\
& = & \sum_{i=1}^m
\left(\sum_{j=1}^n jA_{ij}-{r_i+1\choose2}\right)
+\bigl|\{i:i\notin S_{r_i}\}\bigr|
+\bigl|\{j:c_j\ \mbox{is not a multiple of $3$}\}\bigr|\ .
\end{eqnarray*}
For each $i$, the sum $\sum_{j=1}^n jA_{ij}$ equals the sum of indices of the positions
of the $r_i$ ones in row $i$ of the $(0,1)$-matrix $A$, and is at least $r_i+1\choose2$,
with equality precisely when the ones occupy the first $r_i$ positions.
Thus $\F(A)\geq 0$. Equality holds precisely when the ones in each row occupy its
first $r_i$ positions, $i\in S_{r_i}$ for every $i$, and every column sum is a multiple of $3$.

Suppose $\F(A)=0$. Since $S_0=\emptyset$ and $i\in S_{r_i}$, every
row sum is positive. For $j=1,\ldots,n$, let $I_j=\{i:r_i=j\}$. Set $c_{n+1}=0$.
Since in each row $i$, the ones occupy the first $r_i$ positions, column $j$
contains one entry equal to one for every row $i$ with $r_i\geq j$, so $|I_j|=c_j-c_{j+1}$.
Hence $|I_j|$ is a multiple of three. Moreover, $I_j\subseteq S_j$ and $|S_j|=3$,
so each nonempty $I_j$ equals $S_j$. The nonempty $I_j$, and therefore also
the corresponding sets $S_j$, form a partition of $[m]$.

Conversely, suppose a subfamily of the $S_j$ partitions $[m]$.
For each $i$, let $S_j$ be the unique selected set containing $i$.
Place ones in the first $j$ positions of row $i$ and zeros elsewhere.
Then $r_i=j$ and $i\in S_{r_i}$. Each selected $S_j$ contributes
three ones to each of the first $j$ columns and zero to the remaining
columns. Thus every column sum is a multiple of three and $F(A)=0$.

Clearly, the functions are computable in time polynomial in $m,n$. So there is a partition if and
only if the optimal objective value of the line sum problem is $0$, completing the proof. \epr

\section{Proof of the complete graph theorem}
\label{proof_complete}

The proof incorporates ingredients from the proof in the previous section.
Given input $S_1,\dots,S_n\subseteq[m]$ to the partition by $3$-sets problem,
define functions $f_i,g_j$ as in \S \ref{proof_line}, and extend them to functions
$f_i,g_j:\Z\rightarrow\Z$ with values set to $0$ outside their domains in \S \ref{proof_line}.

Let $r:=m+n$ and let $t:=m\cdot{n+1\choose2}$. Let $G:=K_r$ be the complete graph over $V:=U\uplus W$
where $U:=\{u_1,\dots,u_m\}$ and $W:=\{w_1,\dots,w_n\}$. Define functions $h_v$ for vertices $v\in V$ by
$$h_{u_i}(x)\ :=\ f_i(x-(m-1))+t\cdot((m-1)-x)\ ,\quad i=1,\dots,m\ ,$$
$$h_{w_j}(x)\ :=\ \ g_j(x)+t\cdot x\ ,\quad j=1,\dots,n\ .$$

We now show that the optimal value of the degree sequence optimization problem over $G=K_r$ with
the functions $h_v$ is $0$ if and only if some subfamily of the $S_j$ partitions $[m]$.

Consider any subset $F\subseteq E$ of the set of edges of $G=K_r=(V,E)$ and the function value
\begin{eqnarray*}
\F(F)
& = & \sum_{v\in V}h_v(d_v(F)) \\
& = & \sum_{i=1}^m (f_i(d_{u_i}(F)-(m-1))+t\cdot((m-1)-d_{u_i}(F)))
+\sum_{j=1}^n (g_j(d_{w_j}(F))+t\cdot d_{w_j}(F)) \\
& = & t\cdot\left(2\cdot{m\choose2}-\sum_{i=1}^m d_{u_i}(F)+\sum_{j=1}^n d_{w_j}(F)\right) \\
& & +\sum_{i=1}^m f_i(d_{u_i}(F)-(m-1))+\sum_{j=1}^n g_j(d_{w_j}(F))\ .
\end{eqnarray*}
Since $f_i(x)\geq-{n+1\choose2}$ and $g_j(x)\geq 0$ for all $i$, $j$ and $x$,
and $t=m\cdot{n+1\choose2}$, we obtain
$$\F(F)\ \geq\ m\cdot{n+1\choose2}
\cdot\left(2\cdot{m\choose2}-\sum_{i=1}^m d_{u_i}(F)+
\sum_{j=1}^n d_{w_j}(F)\right)-m\cdot{n+1\choose2}\ .$$
Consider $D(F):=2\cdot{m\choose2}-\sum_{i=1}^m d_{u_i}(F)+\sum_{j=1}^n d_{w_j}(F)$.
The contribution of an edge $e\in F$ to $D(F)$ is $0$ when $e$ has one vertex in $U$ and one vertex
in $W$, is $-2$ when $e$ has both vertices in $U$, and is $2$ when $e$ has both vertices in $W$.
As the maximum number of edges with both vertices in $U$ is $m\choose 2$, we see that
$D(F)\geq 0$ with equality if and only if $U$ is a clique in $(V,F)$ and $W$ is an independent
set in $(V,F)$. If this is not the case, then $D(F)\geq 2$ hence $\F(F)>0$.
Suppose now $U$ is a clique and $W$ is independent. Let $\bar G:=(V,\bar E)=K_{m,n}$ be the complete bipartite graph
with bipartition $V:=U\uplus W$ and let $\bar F:=F\cap\bar E$ be the restriction of $F$ to $\bar E$.

Since $U$ is a clique and $W$ is an independent set, we have
$d_{u_i}(F)-(m-1)=d_{u_i}(\bar F)$ and $d_{w_j}(F)=d_{w_j}(\bar F)$ for all $i,j$.
Letting $A$ be the matrix corresponding to the bipartite graph $(V,\bar F)$ as in \S \ref{intro},
we have $d_{u_i}(\bar F)=r_i(A)$ and $d_{w_j}(\bar F)=c_j(A)$ for all $i,j$, and $D(F)=0$, so
$$\F(F)\ =\ t\cdot D(F)+\sum_{i=1}^m f_i(r_i(A))+\sum_{j=1}^n g_j(c_j(A))\ =\ \F(A)\ .$$
So $\F(F)\geq 0$ with equality if and only if a subfamily of
the $S_j$ partitions $[m]$, as shown in \S \ref{proof_line}.

Summarizing, $\F(F)=0$ if and only if $U$ is a clique and $W$ is an independent set
in $(V,F)$ and $\F(A)=0$ where $A$ is the matrix corresponding to the bipartite graph
$(V,\bar F)$, which holds if and only if there is a subfamily of the $S_j$
forming a partition of $[m]$, completing the proof. \epr

\section*{Acknowledgments}

The author was partially supported by the Dresner chair at the Technion.
The author was assisted in this work by ChatGPT, but takes full responsibility for the content of this article.

\end{document}